\documentclass{article}

\usepackage{arxiv}

\usepackage[utf8]{inputenc} 
\usepackage[T1]{fontenc}    
\usepackage{hyperref}       
\usepackage{url}            
\usepackage{booktabs}       
\usepackage{amsmath}
\usepackage{amsfonts}       
\usepackage{nicefrac}       
\usepackage{microtype}      
\usepackage{lipsum}
\usepackage{graphicx}
\usepackage{xcolor}
\usepackage[section]{placeins}
\graphicspath{ {./images/} }
\usepackage[normalem]{ulem}
\usepackage{subcaption}
\usepackage[final]{listings} 
\newcommand{\affil}[1]{\textsuperscript{\normalfont #1}}
\newcommand{\affiliation}[2]{\par\vspace{4pt}\normalfont\footnotesize\textsuperscript{#1}#2}

\newenvironment{plainlanguagesummary}{%
  \par
  \vspace{6pt}%
  \begingroup
  \small 
  \noindent\textbf{Plain Language Summary}\par\vspace{2pt}%
  \noindent\ignorespaces
}{%
  \par
  \endgroup
}

\title{Autoencoder-based Background Error Covariance Model}

\author{%
  \parbox{0.75\textwidth}{%
    \centering
    {\normalsize\bfseries
      Liam Adams\affil{1}, Yannick Trémolet\affil{1}, François Hébert\affil{1}, Clémentine Hardy Gas\affil{1}, Thomas Auligné\affil{1}, and Dale Barker\affil{2}%
    }\\[6pt]
    \affiliation{1}{Joint Center for Satellite Data Assimilation (JCSDA), University Corporation for Atmospheric Research (UCAR), Boulder, CO}
    \affiliation{2}{Centre for Climate Research Singapore (CCRS), Meteorological Service Singapore (MSS), National Environment Agency (NEA), Singapore}
  }%
}

\begin{document}
\maketitle
\begin{abstract}
    The background error covariance matrix, $\mathbf{B}$, is central to variational data assimilation, as it determines how information from observations is spread in space and between variables, and so ensures that the analysis is physically consistent. However, $\mathbf{B}$ cannot be estimated directly, since the true state can never be observed, and even if it could, the matrix would be far too large to store or apply explicitly. Instead, $\mathbf{B}$ is often modelled using the control variable transform method through hand-crafted operators, which are calibrated on surrogate data such as forecast differences or ensembles of background forecasts. Here, we investigate a machine learning approach in which an autoencoder is used to learn a flow dependent control variable transform in 2 parts. First, the covariance of ensembles of background forecasts is estimated in the autoencoder's latent space. And then, this latent space covariance is mapped to model space using the Jacobian of the decoder. Through single observation experiments we show that the resulting $\mathbf{B}$ captures physically plausible background error structures, such as approximate geostrophic balance, and that these structures depend on the background state. However, we also show that the autoencoder has a limited ability to represent the differences between ensemble members, which is likely to restrict how accurately background error structures can be learned from ensemble data. These results show that the approach has promise, but that learning a representation suited to background error perturbations, rather than only to atmospheric states, remains a key challenge.
    \begin{plainlanguagesummary}
    To perform a weather forecast, an estimate of the current state of the atmosphere is needed. Variational data assimilation is a method that combines weather observations and a short forecast, called the background, to estimate the state. To be able to combine these sources of information, the method fundamentally relies on knowing how accurate the background is likely to be, and how its errors at different places and between different quantities such as temperature and wind are related. This description is called the background error covariance. In this paper, we explore a machine learning based approach to estimating the background error covariance. We show that this approach leads to a background error covariance that contains plausible weather relationships and changes with the weather situation. However, we also show that the machine learning model's errors in reproducing the atmosphere are about as large as the errors in the background, which limits how accurately it can represent them. Further research is needed to reduce these errors and improve the estimated background error covariance.
    \end{plainlanguagesummary}
\end{abstract}

\section{Introduction}
\label{sec:introduction}

The accuracy of weather forecasts depends on having accurate initial conditions. Variational data assimilation is one of the most common approaches to estimating the initial conditions, and it does so by combining meteorological observations with a short-range forecast, called the background. From a Bayesian perspective, the background is the mean of a Gaussian probability distribution, called the prior, which represents our knowledge of the initial conditions before the observations are taken into account. The covariance of this distribution is called the background error covariance.

The background error covariance has multiple critical roles \cite{fisher2003BECM}. It determines how information from observations is spread through model space, both spatially, and between fields. Additionally, it determines whether increments are consistent with the statistical and dynamical structure of the atmosphere.

Quantifying the background error covariance is, however, problematic for a number of reasons. First, the true state of the atmosphere is unmeasurable and thus one cannot directly observe the background error \cite{fisher2003BECM}. This makes it necessary to infer its statistics indirectly. Practically, due to the typical size of the state vector, the covariance matrix is too large to be stored and manipulated on computing systems today, meaning trade-offs need to be made in its representation and computation \cite{fisher2003BECM}. And finally, the amount of data available to quantify the covariance is limited making it difficult to obtain an accurate estimate.

Typically, background error covariance modelling involves defining a structured representation of the $\mathbf{B}$ matrix that trades off accuracy for computational tractability \cite{fisher2003BECM}. This is done by making assumptions such as separability of horizontal and vertical correlations, and linear balance relationships between variables, that fix the form of the $\mathbf{B}$ matrix in advance. The parameters of this fixed structure are then calibrated using surrogate forecast errors accumulated over a period of between a month and a season \cite{bannister2008a}. This way of estimating $\mathbf{B}$ captures the climatological covariances and is often called a static or parametric $\mathbf{B}$. An alternative approach, called an ensemble $\mathbf{B}$, estimates $\mathbf{B}$ directly from an ensemble of short-range forecasts valid at the analysis time, or times within a few hours of the analysis time \cite{bannister2017}, and it captures flow-dependent covariances. However, these ensembles are expensive to obtain, and therefore the affordable ensemble size is relatively small compared to the dimension of the model state. At operational centres, the ensemble size ranges from tens to low hundreds of members \cite{bannister2017}, and the sampling error due to the limited ensemble size results in spurious long-range correlations. To overcome this, localisation is used to suppress these spurious correlations \cite{gaspari1999, hamill2001}, although this requires localisation length scales, which themselves must be estimated. In practice, operational centres often combine the two approaches in hybrid formulations that blend a static and a localised ensemble $\mathbf{B}$ \cite{bannister2017}.

Alternatively, machine learning offers a route to background error covariance modelling that can allow the form of the B matrix to be learned, alongside its parameters, from data potentially capturing more complex relationships.

This paper explores the feasibility of taking a machine learning based approach, relying on autoencoders to model the B matrix. This approach involves 3 parts. First, an autoencoder is trained to reconstruct atmospheric states. Second, the autoencoder is used in conjunction with ECMWF's AIFS model \cite{lang2024aifs} to generate a background error covariance matrix in the latent space of the autoencoder using forecast differences. Finally, the latent space B matrix is mapped to model space using the linearised decoder.

The paper is organised as follows: Section~\ref{sec:background} introduces the general autoencoder architecture, and the control variable transform approach to background error covariance modelling.
Section~\ref{sec:method} describes the method used to model a B matrix using an autoencoder based approach. Section~\ref{sec:results} presents the results obtained from this approach, and Section~\ref{sec:conclusion} outlines our main conclusions.

\section{Background}
\label{sec:background}

\subsection{Autoencoders}
\label{sec:background:ae}

Autoencoders are a type of neural network architecture trained with the aim of learning a compression and decompression scheme for a data distribution given a finite sample \cite{hinton2006reducing}. The defining aspect of an autoencoder architecture is the presence of an information bottleneck. This bottleneck is critical, as it forces the neural networks to identify redundancy in the data when training the networks, which results in a representation that generalises to data not seen in training.

An autoencoder architecture is conventionally partitioned into two parts. The encoder, $E_{\phi}:\mathbb{R}^n\rightarrow\mathbb{R}^m$, where $m\le n$, which maps inputs to their compressed representations. And the decoder, $D_{\theta}:\mathbb{R}^m\rightarrow\mathbb{R}^n$, which reconstructs inputs from their compressed representations. Here $\phi$ and $\theta$ denote the learnable parameters of the neural networks. Furthermore, we refer to $\mathbb{R}^{m}$ as the latent space and to $\mathbf{z} = E_{\phi}(\mathbf{x})$ as the latent state corresponding to the model state $x$.

Let $\mathcal{D}_{\mathrm{train}}=\{\mathbf{x}_i\}^{N}_{i=1}$ be a finite set of training samples drawn from a data distribution. For continuous input data, as is considered here, the parameters of the autoencoder are commonly trained by minimising mean squared reconstruction error,

\begin{equation}
  \label{eq:ae-loss}
  \ell(\phi, \theta)
  \;=\; \frac{1}{N} \sum_{i=1}^{N}
  \left\lVert D_{\theta}\!\left( E_{\phi}(\mathbf{x}_i) \right) - \mathbf{x}_i \right\rVert^{2}.
\end{equation}

Within atmospheric science, applications of autoencoders have already been reported. In \cite{han2024cra5extremecompressionera5} a variational autoencoder was trained on part of the ERA5 reanalysis dataset and then used to compress 226.2\,TB of the ERA5 dataset to 0.7\,TB. That work introduced the Atmospheric Circulation Transform (ACT) as an alternative to existing shifted-window transformers with the novel difference being that the window-attention within each block is assigned, in turn, one of three fixed shapes. These window shapes were designed around atmospheric circulation patterns.

In \cite{fan2026physically} an autoencoder built on the same ACT architecture as \cite{han2024cra5extremecompressionera5} was used to perform variational data assimilation in its latent space. The encoder mapped the background state into latent space, where minimisation was carried out, and the decoder formed part of the observation operator. The B matrix for the latent space cost function was obtained by applying the NMC method on the latent representations of forecast pairs valid at the same time, and was found to be approximately diagonal. That work also showed that minimising the latent space cost function is equivalent to minimising the model space cost function when the decoder is locally affine and its reconstruction is error-free. The presented results demonstrate their decoder to be locally approximated as an affine function.

A similar latent space variational data assimilation approach was taken in \cite{melinc2026unified}, in which the latent space B matrix was again obtained by application of the NMC method in latent space, and again the it was found that this latent space B matrix could be approximated by its diagonal.

When referring to the trained, fixed weights, encoder and decoder we will use notation $E$ and $D$ respectively, without the parameters $\phi$ and $\theta$.

\subsection{Background Error Covariance}
\label{sec:background:bec}

In variational data assimilation the background error covariance shows up as the covariance of a Gaussian approximation to the prior, centered on the background forecast, $\mathbf{x}_b$ \cite{bannister2008a}. With prior $x\sim N(\mathbf{x}_b, \mathbf{B})$, and observation errors assumed to be distributed as $N(0, \mathbf{R})$, the negative log of the posterior is, up to an additive constant, the 3D-Var cost function:
\begin{equation}
\label{eq:3dvar-cost}
J(\mathbf{x})=\frac{1}{2}(\mathbf{x}-\mathbf{x}_b)^{\mathrm{T}}\mathbf{B}^{-1}(\mathbf{x}-\mathbf{x}_b) + \frac{1}{2}(\mathbf{y} - \mathcal{H}(\mathbf{x}))^{\mathrm{T}}\mathbf{R}^{-1}(\mathbf{y} - \mathcal{H}(\mathbf{x}))
\end{equation}

The cost function is made up of 2 terms. The first, $J_b(\mathbf{x})=\frac{1}{2}(\mathbf{x}-\mathbf{x}_b)^{\mathrm{T}}\mathbf{B}^{-1}(\mathbf{x}-\mathbf{x}_b)$, is the cost associated with the state, $\mathbf{x}$, deviating from the background state, $\mathbf{x}_b$, and is weighted by the covariance of the background error, $\mathbf{B}$. The second, $J_o(\mathbf{x})=\frac{1}{2}(\mathbf{y} - \mathcal{H}(\mathbf{x}))^{\mathrm{T}}\mathbf{R}^{-1}(y - \mathcal{H}(\mathbf{x}))$, is the cost associated with deviation between the observations, $\mathbf{y}$, and the model equivalent observations, $\mathcal{H}(\mathbf{x})$, generate by applying the observation operator $\mathcal{H}$ to the state. This term is weighted by covariance of the observation errors $\mathbf{R}$.

Due to the limited number of observations and their non-uniform spatial density, the observations alone do not fully constrain $\mathbf{x}$, and so the background term, $J_b(\mathbf{x})$, regularises what would otherwise be an ill-posed problem \cite{asch2016DA}. The background error covariance is fundamental in determining the nature of the regularisation, acting to spread observational information and ensure physically consistent increments \cite{bannister2008a}.

As noted in the introduction, estimating $\mathbf{B}$ is problematic both because of the inability to directly sample the background error, $\mathbf{\epsilon}_b=\mathbf{x}_b-\mathbf{x}_t$, due to the true state, $\mathbf{x}_t$, being unobservable, and because the large size of the matrix makes it impossible to even store it \cite{fisher2003BECM}. In place of measuring $\mathbf{\epsilon}_b$, surrogate statistics are used.

\begin{itemize}
\item{\textbf{forecast differences}}: the covariance of differences between forecasts of differing lengths that are valid at the same time. These are straight-forward to obtain but describe the growth of forecast error over the lead time interval rather than short forecast errors \cite{bannister2008a}.

\item{\textbf{ensembles of analyses}}: perturbed observations and backgrounds are run through the analysis system to produce an ensemble of analysis. This requires the observation errors to be well known since this information is used to define the perturbations, and yields estimates of $\mathbf{B}$ that are conditioned on the actual analysis system in use \cite{fisher2003BECM}.
\end{itemize}

The covariance of background forecast errors is often modelled using the control variable transform method \cite{bannister2008b} in which $\mathbf{B}$ is modelled as the factorization $\mathbf{B}=\mathbf{U}\mathbf{U}^{\mathrm{T}}$ where $\mathbf{U}$ is called the control variable transform. This factorisation ensures that the modelled $\mathbf{B}$ is symmetric and positive semi-definite for any $\mathbf{U}$, and hence a valid covariance. To make the problem tractable, $\mathbf{U}$ is then modelled as a composition of physically motivated linear operators with relatively few degrees of freedom compared to a dense $\mathbf{U}$, and calibrated on surrogate statistics. The linear operators typically include a parameter transform based on balance relationships that map model variables to approximately uncorrelated balanced and unbalanced components, as well as vertical and horizontal operators that model spatial correlations. The result of this approach to modelling $\mathbf{B}$ is a structured parameterised model fitted to data, and it is this predetermined structure that machine learning methods may allow us to relax.

\section{Method}
\label{sec:method}

\subsection{Data}
\label{sec:method:data}

The autoencoder was trained using 22 years of the hourly ERA5 reanalysis dataset \cite{hersbach2020era5}, obtained from the Copernicus Climate Change Service Climate Data Store~\cite{era5pl_entry, era5pl_dataset, era5sl_entry, era5sl_dataset} and interpolated to a latitude-shifted (cell-centered) $1^\circ$ regular lat-lon grid with with latitudes at $89.5^\circ$N, $88.5^\circ$N, \ldots, $89.5^\circ$S and longitudes at $0^\circ$, $1^\circ$, \ldots, $359^\circ$E. The variables used for the training are listed in Table~\ref{tab:ae-variables}. The 22 years of data spanned the years 2000 to 2021, and was partitioned as follows: the first 19 years were used as the training set, the next 2 year were used as the validation set, and the final year was used as the test set.

\begin{table}[htbp]
\caption{Variables used to train the autoencoder. Level type "PL" indicates a field made up of 13 pressure levels, and the level type "SFC" indicates a surface field. The 13 pressure levels are 50, 100, 150, 200, 250, 300, 400, 500, 600, 700, 850, 925, and, 1000 hPa.}
 \label{tab:ae-variables}
  \centering
  \begin{tabular}{lll}
    \toprule
    Variable & Short Name  & Level Type \\
    \midrule
    Geopotential             & z   & PL  \\
    Specific Humidity        & q   & PL  \\
    U Component of Wind      & u   & PL  \\
    V Component of Wind      & v   & PL  \\
    Temperature              & t   & PL  \\
    2 m Temperature          & 2t  & SFC \\
    Mean Sea-level Pressure  & msl & SFC \\
    10 m U Component of Wind & 10u & SFC \\
    10 m V Component of Wind & 10v & SFC \\
    \bottomrule
  \end{tabular}
\end{table}

\subsection{Autoencoder}
\label{sec:method:ae}

Our autoencoder is a U-shaped fully convolutional residual network with no skip connections from the encoder to the decoder, that we train using reconstruction error, and developed using PyTorch \cite{paszke2019pytorch}. To respect the topology of the globe, all of the spatial convolution layers are 2D and use spherical padding that wraps periodically in longitude and continues across the poles (mirrored in latitude and shifted by $180^\circ$ in longitude), the same as was presented in \cite{melinc2026unified}. All of the normalisation layers use GroupNorm \cite{wu2018groupnorm}. We use GELU as our activation function \cite{hendrycks2017gelu}. The network is made up of 4 main components, and we define components using the notation \texttt{Name(x; settings)}, where \texttt{Name} is the name of the layer, \texttt{x} is the input, and \texttt{settings} (after the semicolon) are fixed hyperparameters of the layer, such as kernel size and stride. Each component call should be assumed to denote a distinct layer with its own learnable parameters,
\begin{itemize}
    \item{\textbf{\texttt{ConvUnit}}}: a pre-activation pattern (normalise, activate, convolve) 2D convolution layer with a default stride of $1\times 1$,
    \begin{lstlisting}
    ConvUnit(x; kernel, stride=1) := Conv2d(GELU(GroupNorm(x)); kernel, stride)
    \end{lstlisting}
    \item{\textbf{\texttt{ResBlock}}}: a residual block made up of 2 sequential $7\times 7$ kernel size \texttt{ConvUnit}s on the residual branch,
    \begin{lstlisting}
    ResBlock(x)   := x + ConvUnit(ConvUnit(x; kernel=7); kernel=7)
    \end{lstlisting}
    \item{\textbf{\texttt{DownSample}}}: a $3\times3$ kernel size \texttt{ConvUnit} with a $2\times2$ average pooling applied after the activation and before the convolution,
    \begin{lstlisting}
    DownSample(x) := Conv2d(AvgPool2d(GELU(GroupNorm(x)); kernel=2, stride=2); kernel=3)
    \end{lstlisting}
    \item{\textbf{\texttt{UpSample}}}: a nearest neighbour resize from the $\mathrm{height}\times \mathrm{width}$ shape (treated as the last 2 dimensions of the given tensor) at one level to that at the next (an exact factor of 2 in each dimension), followed by a $3\times3$ kernel size \texttt{ConvUnit},
    \begin{lstlisting}
    UpSample(x)   := ConvUnit(ResizeNearest(x); kernel=3)
    \end{lstlisting}
\end{itemize}

The encoder consists of a convolutional stem, followed by four levels of two residual blocks each, with a downsampling unit between consecutive levels, so that each level works at a progressively coarser horizontal resolution with more channels. A final $1\times 1$ convolution projects the output to the latent shape. This structure can be seen in Table~\ref{tab:encoder-arch}. The input to the encoder is a single tensor containing the horizontal slices of our data stacked along the first dimension. As noted in Section~\ref{sec:method:data}, our data is on a shifted regular $1^\circ$ lat-lon grid and so has a horizontal shape of $180\times360$. Additionally, we have 5 pressure level variables on 13 levels and 4 surface fields which amounts to 69 horizontal slices, giving an input tensor shape of $69\times180\times360$. Before the stem, the latitude dimension is extended by two rows beyond each pole (mirrored across the pole and shifted by $180^\circ$ in longitude) to 184 rows, so that each downsampling exactly halves the grid.

The output of the encoder consists of 48 channels on a $23\times45$ grid stored as a single $48\times23\times45$ tensor.

\begin{table}[htbp]
 \caption{Architecture of the encoder.}
 \label{tab:encoder-arch}
  \centering
  \begin{tabular}{lll}
    \toprule
    Step & Operation & Output Shape \\
    \midrule
    Input & $\cdot$ & $69 \times 180 \times 360$ \\
    Pole padding & \texttt{PadLat(2)} & $69 \times 184 \times 360$ \\
    Stem & $\texttt{Conv2d(kernel=7)}$ & $32 \times 184 \times 360$  \\
    L0 & 2 \texttt{ResBlock}s $\rightarrow$ \texttt{DownSample} & $64 \times 92 \times 180$ \\
    L1 & 2 \texttt{ResBlock}s $\rightarrow$ \texttt{DownSample} & $128 \times 46 \times 90$ \\
    L2 & 2 \texttt{ResBlock}s $\rightarrow$ \texttt{DownSample} & $256 \times 23 \times 45$ \\
    L3 & 2 \texttt{ResBlock}s $\rightarrow$ \texttt{GroupNorm} $\rightarrow$ \texttt{GELU} $\rightarrow$ $\texttt{Conv2d(kernel=1)}$ & $48 \times 23 \times 45$ (latent)  \\
    \bottomrule
  \end{tabular}
\end{table}

The decoder mirrors the encoder. Its input is a latent space state in the form of $48\times23\times45$ tensor. The first layer is a $1\times 1$ convolution that projects the 48 latent channels to 256 channels. This is followed by four levels of two residual blocks each, with an upsampling unit (nearest-neighbour resize followed by a $3\times 3$ convolution) between consecutive levels, so that each level works at a progressively finer horizontal resolution with fewer channels. Finally, a $1\times 1$ convolution output head maps the result back to the 69 physical channels, and the extra rows beyond the poles are removed. This structure can be seen in Table~\ref{tab:decoder-arch}.

\begin{table}[htbp]
 \caption{Architecture of the decoder.}
 \label{tab:decoder-arch}
  \centering
  \begin{tabular}{lll}
    \toprule
    Step & Operation  & Output Shape \\
    \midrule
    Latent & $\cdot$ & $48 \times 23 \times 45$ \\
    Latent projection & \texttt{Conv2d(kernel=1)} & $256 \times 23 \times 45$  \\
    L3 & 2 \texttt{ResBlock}s $\rightarrow$ \texttt{UpSample} & $128 \times 46 \times 90$ \\
    L2 & 2 \texttt{ResBlock}s $\rightarrow$ \texttt{UpSample} & $64 \times 92 \times 180$ \\
    L1 & 2 \texttt{ResBlock}s $\rightarrow$ \texttt{UpSample} & $32 \times 184 \times 360$ \\
    L0 & 2 \texttt{ResBlock}s $\rightarrow$ \texttt{GroupNorm} $\rightarrow$ \texttt{GELU} $\rightarrow$ \texttt{Conv2d(kernel=1)} & $69 \times 184 \times 360$ \\
    Pole crop & \texttt{CropLat(2)} & $69 \times 180 \times 360$ (output) \\
    \bottomrule
  \end{tabular}
\end{table}

The autoencoder was trained for 50 epochs on z-score normalised ERA5 reanalysis data as described in Section~\ref{sec:method:data} using a batch size of 32. A latitude-weighted mean squared error loss was used, in which the error of each variable is measured in units of the geometric mean of its climatological standard deviation and its ensemble-spread standard deviation. AdamW was used as the optimization algorithm \cite{loshchilov2019adamw}. A cosine-decay learning rate schedule with linear warm-up was used, where the linear warm-up was done over the first 10\% of the training steps, starting at $2\times10^{-6}$ and rising to $2\times10^{-4}$, at which point cosine-decay becomes active, decaying to $2\times10^{-5}$.

\subsection{Background Error Covariance Model}
\label{sec:method-becm}

Our model of the background error covariance is formed in two steps: (1) a dataset of ensemble members are forecast forward 6hr, then mapped to latent space where the covariance of member minus ensemble mean differences are computed, then (2) this latent space covariance is mapped to model space using the Jacobian of the decoder.

Let $\mathcal{D}_{\mathrm{ens}} = \{(\mathbf{x}_{1}^{(k)}, ..., \mathbf{x}_{N}^{(k)})\}_{k=1}^{K}$ be a set of $K$ tuples of $N$ ensemble members in model space, let $\mathcal{M}$ be a 6hr forecast model, and let $\mathbf{z}_{n}^{(k)}=E(\mathcal{M}(\mathbf{x}_{n}^{(k)})$ be the encoding of ensemble member, $\mathbf{x}_{n}^{(k)}$, in latent space. From this we define the latent space increments as,
\begin{equation}
  \label{eq:ens-pert}
  \mathbf{\epsilon}_{n}^{(k)} \;=\; \mathbf{z}_{n}^{(k)} - \bar{\mathbf{z}}^{(k)},\quad\text{where}\quad\bar{\mathbf{z}}^{(k)} \;=\; \frac{1}{N}\sum^{N}_{n=1}\mathbf{z}_{n}^{(k)}
\end{equation}

The latent space covariance is then estimated as the average unbiased covariance across \(K\) groups, each containing \(N\) samples
\begin{equation}
  \label{eq:bz}
  \mathbf{B}_\mathbf{z} \;=\; \frac{1}{K(N-1)} \sum_{k=1}^{K}\sum_{n=1}^{N} \mathbf{\epsilon}_{n}^{(k)} \left(\mathbf{\epsilon}_{n}^{(k)}\right)^{\mathrm{T}}.
\end{equation}

Let $\mathbf{x}_b$ be the background state in model space, $\mathbf{z}_b = E(\mathbf{x}_b)$ its latent representation, $\mathbf{G}(\mathbf{x})=\frac{\partial D}{\partial \mathbf{z}}$ be the Jacobian of the decoder about the point $\mathbf{z}=E(\mathbf{x})$, and $\mathbf{T}$ a linear interpolation from the shifted $1^\circ$ lat-lon grid used as the input and output grid of the autoencoder to the model grid. The latent background error is taken to be Gaussian with covariance $\mathbf{B}_z$. Under a linear transformation, a Gaussian distribution remains Gaussian. Let $\mathbf{A}$ be a linear map, and $\mathbf{\Sigma}$ a covariance matrix, under $\mathbf{A}$ the covariance becomes $\mathbf{A}\mathbf{\Sigma}\mathbf{A}^{\mathrm{T}}$. We chose to use the first-order approximation of the decoder about $\mathbf{z}_b$ to map the latent space covariance into model space, giving
\begin{equation}
  \label{eq:b-model}
  \mathbf{B}(\mathbf{x}_b) \;=\; \mathbf{T}\cdot \mathbf{G}(\mathbf{x}_b) \cdot \mathbf{B}_\mathbf{z} \cdot \mathbf{G}(\mathbf{x}_b)^{\mathrm{T}} \cdot \mathbf{T}^{\mathrm{T}}
\end{equation}

This B matrix is not static due to its dependence on $\mathbf{x}_b$, and it is rank deficient, with at most a rank of 49680, the size of the latent space. Furthermore, let $\mathbf{B}(\mathbf{x}_b)=\mathbf{U}(\mathbf{x}_b)\cdot\mathbf{U}(\mathbf{x}_b)^{\mathrm{T}}$ such that $\mathbf{U}(\mathbf{x}_b)=\mathbf{T}\cdot \mathbf{G}(\mathbf{x}_b)\cdot \mathbf{B}_\mathbf{z}^{1/2}$ then we can think of $\mathbf{U}(\mathbf{x}_b)$ as a control variable transform.

In this study we opted to use ECMWF's ERA5 ensemble of analysis dataset, which has $N=10$ ensemble members, and their machine-learning based forecast model AIFS. We used members from 2020, starting at 2020-01-01T06:00:00Z to 2020-12-31T06:00:00Z at a 30 hr frequency.

The software for this work was written with the assistance of Anthropic's Claude Code, and all AI-generated code was reviewed by the authors.

\section{Results}
\label{sec:results}

To determine whether the autoencoder could provide a useful model of the background error covariance matrix, we first looked at structure of the latent space covariance to determine whether it could be approximated by its diagonal. Then we examined the results of single observation experiments looking at the covariance structures and their dependence on the background state. Finally, we considered the reconstruction accuracy of the autoencoder and compared its reconstruction errors with the size of typical background error realisations.

\subsection{Latent Space Background Error Covariance}

In the context of latent space data assimilation, one of the main advantages that an autoencoder based approach to B matrix modelling unlocks is speed-up that comes from being able to solve the problem in a much smaller space. The autoencoder we present here has a latent space of 49,680 dimensions, which is approximately 90 times smaller than that of the model space with roughly 4.5 million dimensions.

It is this large compression ratio that also makes estimating and storing the covariance itself far more tractable. Even so, storing the full latent space covariance for our comparatively small latent space would require roughly 10~GB in single precision floating point type. However, if the latent space covariance were diagonal, the benefits would be substantial as $\mathbf{B}_\mathbf{z}$ would reduce to a single vector of variances, its square root would be trivial to compute, and it would be inexpensive to apply. Previous studies \cite{melinc2026unified, fan2026physically} have found the off-diagonal elements to typically be small compared with the diagonal elements.

\begin{figure}[htbp]
  \centering
  \includegraphics[width=0.9\textwidth]{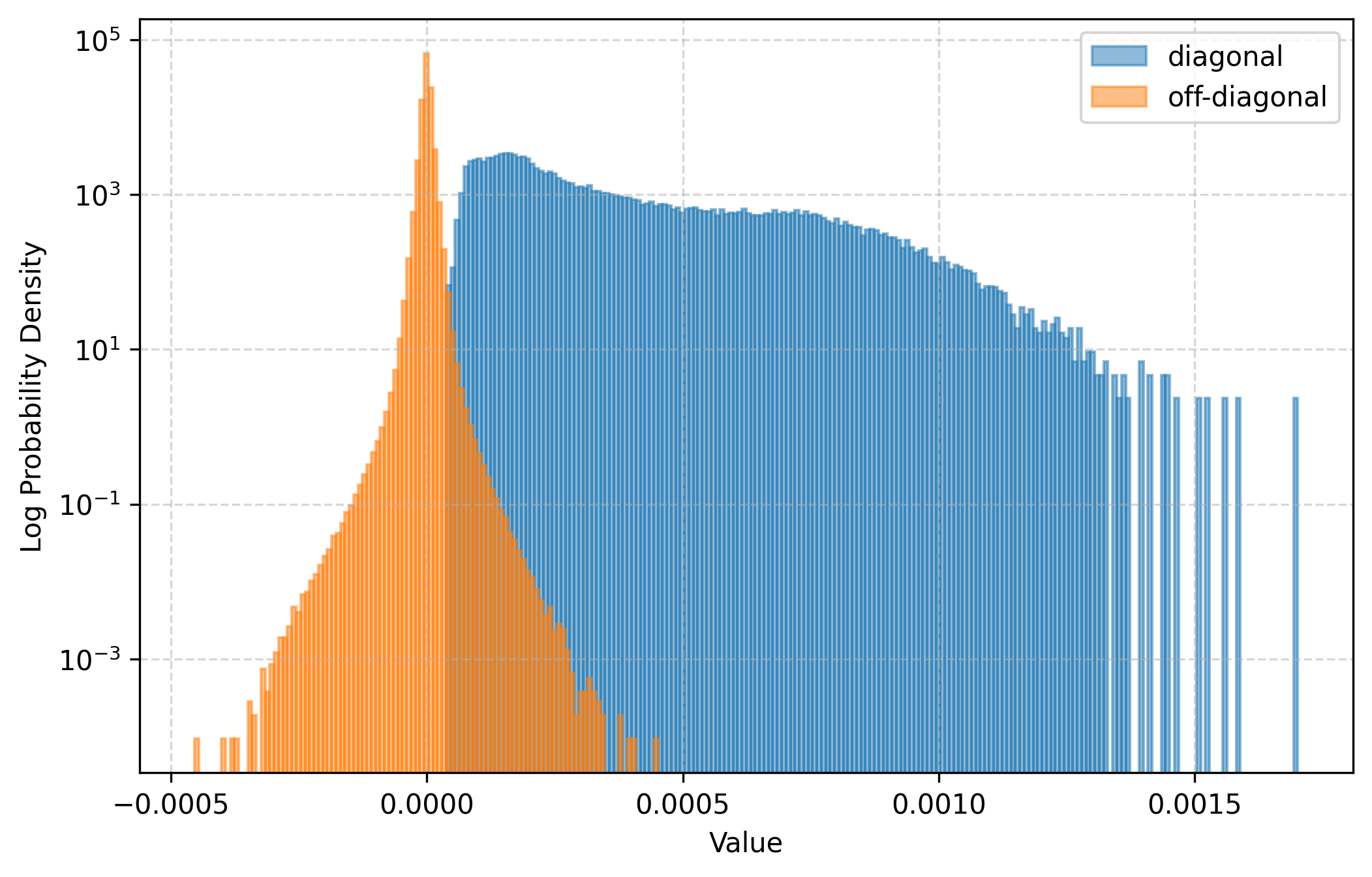}
  \caption{Histograms show the distribution of diagonal and off-diagonal elements of the latent space covariance $\mathbf{B}_\mathbf{z}$. The diagonal histogram has statistics: size=49680, min=4.28e-05, max=0.0017, mean=0.000347, median=0.000249, std=0.000252. The off-diagonal histogram has statistics: off-diagonal: size=2468052720, min=-0.000453, max=0.000444, mean=3.36e-09, median=1.26e-09, std=7.24e-06}
  \label{fig:latent-space-b}
\end{figure}

\begin{figure}[htbp]
  \centering
  \includegraphics[width=0.9\textwidth]{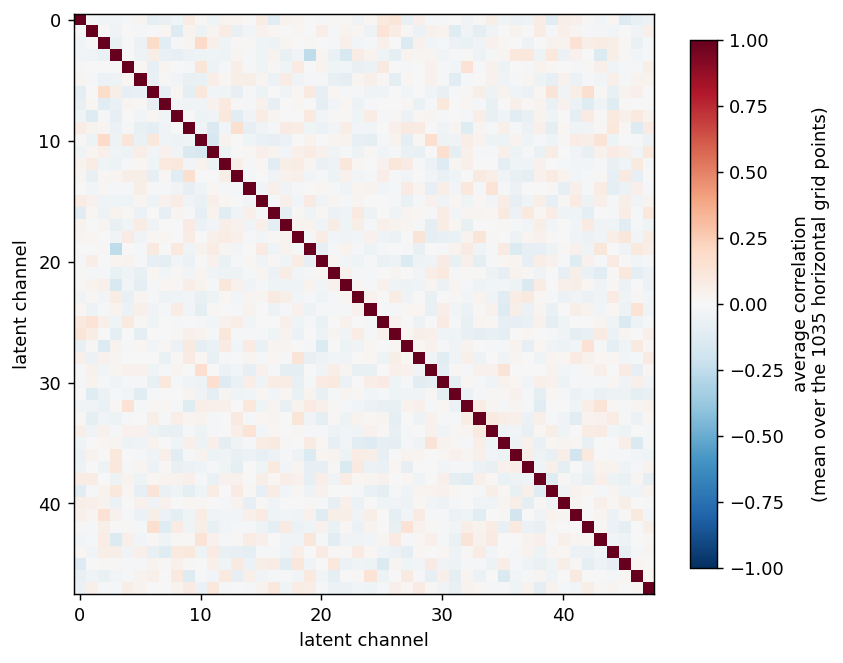}
  \caption{Mean correlation between latent channels, of the latent space covariance $\mathbf{B}_\mathbf{z}$, at the same latent position. For each pair of channels, the correlation between them was computed separately at each of the 1035 latent positions $23\times 45$, and the figure shows the mean of these 1035 correlations. Correlations between channels at different positions are not included.}
  \label{fig:latent-space-b-channel-correlation}
\end{figure}

\begin{figure}[htbp]
  \centering
  \includegraphics[width=0.9\textwidth]{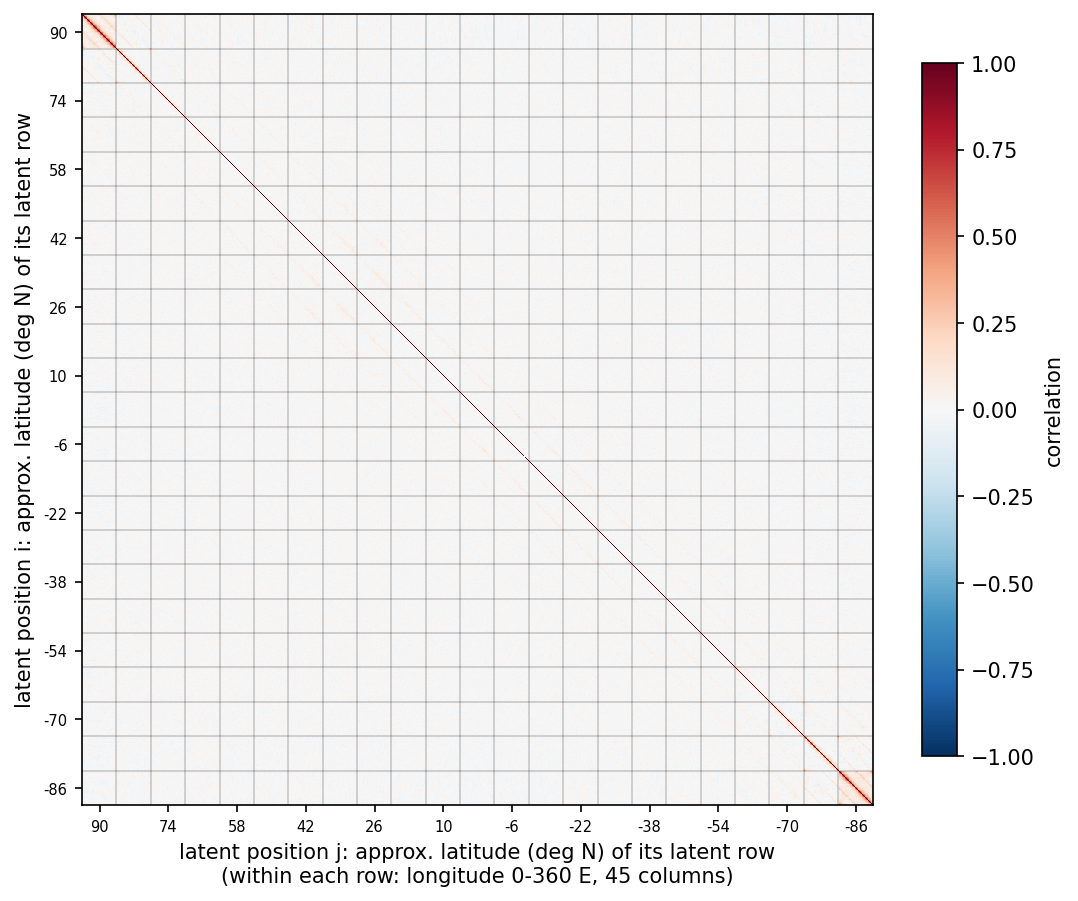}
  \caption{Correlation matrix for latent channel 0 of the latent space covariance $\mathbf{B}_\mathbf{z}$. The latent space has a horizontal shape of 23 × 45, which can be thought of as a lat-lon-like grid. Latent positions are ordered first by the latitude-like index and then by the longitude-like index, so each 45 × 45 tile (outlined by grid lines) contains the spatial correlations between a pair of latent rows, analogous to parallels of the lat-lon grid. The axes are labelled by the approximate physical latitude of each latent row.}
  \label{fig:latent-space-b-spatial-correlation}
\end{figure}

We found that the off-diagonal elements of our latent-space B matrix were on average about two orders of magnitude smaller than the diagonal elements, although the two distributions are not fully separated, as can be seen in Figure~\ref{fig:latent-space-b}. The correlation structure of the latent-space B matrix showed that cross-channel correlations were limited (Figure~\ref{fig:latent-space-b-channel-correlation}). The spatial correlations within a given latent channel were also generally weak, except for stronger correlations in an off-diagonal banded pattern and within the first and last latent rows, which correspond approximately to the polar latitudes. Figure~\ref{fig:latent-space-b-spatial-correlation} shows an example of this spatial correlation structure for latent channel 0. The local, translation-equivariant nature of convolutions means that the latent space of convolution-based autoencoders can retain a spatial structure similar to, but coarser than, that of the input. The banded correlations in Figure~\ref{fig:latent-space-b-spatial-correlation} link latent positions in adjacent latent rows of the same column, and therefore reflect correlations between spatially neighbouring regions. The stronger correlations in the first and last latent rows are likely inherited from the lat-lon grid, on which neighbouring points along a latitude circle converge toward the poles, causing increments at these points to be more correlated; this structure appears to be preserved through the encoder into the latent-space B matrix. Overall, the structure of the latent-space B matrix suggests that approximating it by its diagonal is not unreasonable, although the many weak correlations it neglects may still have a non-negligible combined effect in model space in which each element of the covariance may combine contributions from many latent elements.

\subsection{Single Observation 3D-Var}

Having examined the autoencoder and the latent space B matrix separately, we now consider the complete background error covariance model in a single observation 3D-Var experiment. We used the Joint Effort for Data Assimilation Integration (JEDI) \cite{tremolet2020jedi} data assimilation framework as our data assimilation platform where integration of our GPU-accelerated Python-based background error covariance model was straight-forward. When assimilating a single observation using 3D-Var, the resulting analysis increment is proportional to $\mathbf{B}\mathbf{H}^{\mathrm{T}}$, so is effectively one column of $\mathbf{B}$ up to interpolation from the observation locations to the model grid. This increment thus shows directly the spatial and multivariant structure of the B matrix.

\begin{figure}[htbp]
  \centering
  \includegraphics[width=0.9\textwidth]{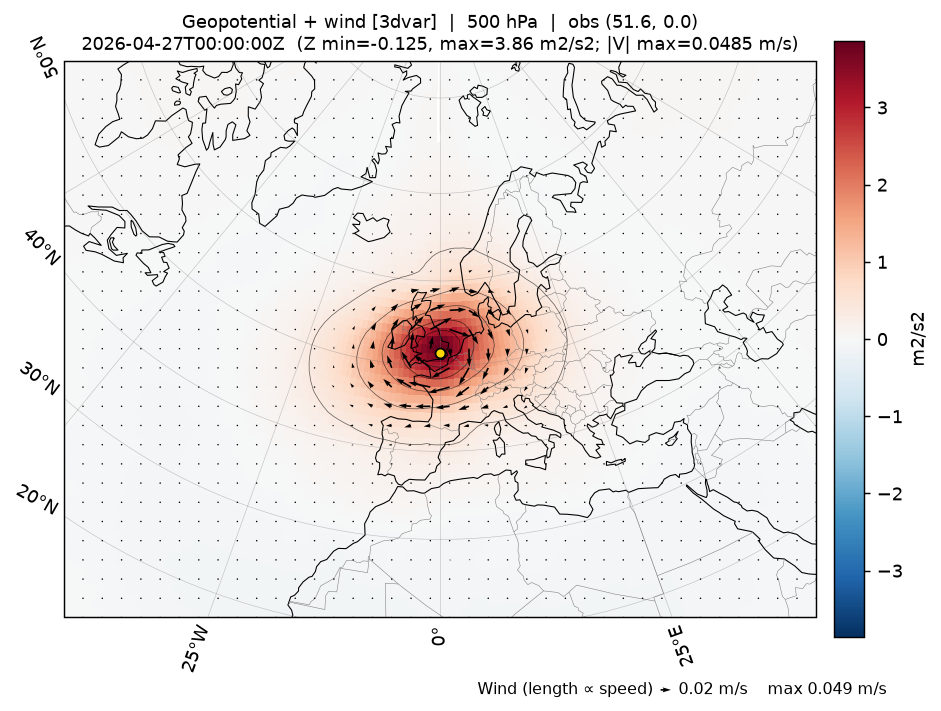}
  \caption{Analysis increment for geopotential and wind at 500 hPa, on 2026-07-02T06:00:00Z, from a single observation 3D-Var experiment. The observation was geopotential at 500 hPa near London ($51.569^\circ$ N, $0.0^\circ$ E) (marked by a yellow dot) with a departure of 300 $\text{m}^2/\text{s}^2$ and an observation error of 100 $\text{m}^2/\text{s}^2$.}
  \label{fig:3dvar-singleobs}
\end{figure}

For this experiment, the standard reduced Gaussian grid, N320, was used as the model grid, and we assimilate a single geopotential observation at 500 hPa near London ($51.569^\circ$ N, $0.0^\circ$ E) with a departure of 300 $\text{m}^2/\text{s}^2$ and an observation error standard deviation of 100 $\text{m}^2/\text{s}^2$. This observation was designed to investigate whether the B matrix captures geostrophic balance. Figure~\ref{fig:3dvar-singleobs} shows the analysis increment for geopotential, and wind at 500 hPa. Structurally, the increment appears like a physically plausible geostrophic response: there is a positive geopotential increment centered over the observation location that decays smoothly with distance, and wind rotating clockwise about the same point that also decay with distance suggesting that the B matrix has indeed learned geostrophic balance to some degree. The amplitude of the geopotential analysis increment at the observation location is 3.828 $\text{m}^2/\text{s}^2$ which is approximately 1\% of the departure.

To check that the minimisation converged, we use the best linear unbiased estimator (BLUE) \cite{bannister2008a},
\begin{equation}
\label{eq:blue}
    \delta \mathbf{x} = \mathbf{B}\mathbf{H}^{\mathrm{T}}\left(\mathbf{HBH}^{\mathrm{T}}+\mathbf{R}\right)^{-1} \mathbf{d}
\end{equation}
where $\delta \mathbf{x} = \mathbf{x}_a - \mathbf{x}_b$ is the analysis increment, $\mathbf{d} = \mathbf{y} - \mathcal{H}(\mathbf{x}_b)$ the departure, $\mathcal{H}$ and $\mathbf{H}$ the observation operator and its linearisation, and $\mathbf{B}$ and $\mathbf{R}$ the background and observation error covariances. For linear $\mathcal{H}$, \eqref{eq:blue} is the minimum of the 3D-Var cost function \cite{bannister2008a}.

Assuming $\mathcal{H}$ is linear, $\mathcal{H}(\mathbf{x}) = \mathbf{H}\mathbf{x}$, and the departures of the observation from the background and from the analysis are $\mathbf{d}_b = \mathbf{y} - \mathbf{H}\mathbf{x}_b$ and $\mathbf{d}_a = \mathbf{y} - \mathbf{H}\mathbf{x}_a$. Applying $\mathbf{H}$ to the analysis increment and adding and subtracting $\mathbf{y}$ gives
\begin{align}
\label{eq:hdx}
    \mathbf{H}\delta\mathbf{x} &= \mathbf{H}(\mathbf{x}_a - \mathbf{x}_b) \nonumber \\
              &= (\mathbf{y} - \mathbf{H}\mathbf{x}_b) - (\mathbf{y} - \mathbf{H}\mathbf{x}_a) \nonumber \\
              &= \mathbf{d}_b - \mathbf{d}_a,
\end{align}
so the projection of the increment onto observation space is the reduction
in the departure produced by the analysis. Applying $\mathbf{H}$ to both sides of
\eqref{eq:blue} then gives
\begin{equation}
\label{eq:blue-obs}
    \mathbf{d}_b - \mathbf{d}_a = \mathbf{HBH}^{\mathrm{T}}\left(\mathbf{HBH}^{\mathrm{T}} + \mathbf{R}\right)^{-1} \mathbf{d}_b.
\end{equation}
For a single observation of a model state field $\mathbf{H}$ is a $1\times n$ row vector, so $\mathbf{R} = \sigma_o^2$ and $\mathbf{HBH}^{\mathrm{T}} = \sigma_b^2$, the background error variance at the observation location, are scalars. If the observation lies on grid point $i$, then $\mathbf{H} = \mathbf{e}_i^{\mathrm{T}}$, the $i$-the unit vector, and $\mathbf{H}\mathbf{x} = x_i$, \eqref{eq:blue-obs} simplifies to,
\begin{equation}
\label{eq:single-ob}
    d_b-d_a = \frac{{\sigma_b}^2}{{\sigma_b}^2 + {\sigma_o}^2}d_b
\end{equation}

Equation~\eqref{eq:single-ob} can be used as a check on the single-observation 3D-Var experiment. Quantities produced by the experiment are contained to the left-hand-side, $d_a$. While the right-hand-side contains quantities fixed beforehand, $d_b$ and $\sigma_o^2$ which we specify, and $\sigma_b$, which we obtain from a single application of $\mathbf{B}$ independently of the experiment. Agreement between the two sides therefore confirms that the minimisation has converged.

For this geopotential single observation experiment, we defined $d=300$ and $\sigma_o=100$, and from inspection of the B matrix we have $\sigma_b=11.367$. Plugging these values in, we get $\mathbf{H}\delta\mathbf{x}=3.827$. From the results of the 3D-Var experiment, we have an $d_b-d_a$  of 3.828 which is similar to what we computed using BLUE indicating that the 3D-Var experiment converged.

Finally, we look at the amplitude of the analysis increment in observation space to gain further insight into what the B matrix has captured. The small weight of the observation space analysis increment compared to the departure comes from the background error variance at the observation location, $\sigma_b=11.3674\;\text{m}^2/\text{s}^2$, which is much smaller than that of the observation-error standard deviation of 100 $\text{m}^2/\text{s}^2$. The spread of the ensemble dataset in model space used to train the latent space B matrix, at the observation location, is about 10.1 $\text{m}^2/\text{s}^2$, and therefore of the same order indicating that the B matrix is capable, at least in this case, of reproducing the variance of its training data.

\subsection{Flow Dependency}

The single observation 3D-Var experiment above only considered one background state, but a significant property of the autoencoder-based B matrix model is that its structure depends on the background state. While the latent space covariance, $\mathbf{B}_\mathbf{z}$, is fixed, the Jacobian of the decoder, $\mathbf{G}(\mathbf{x}_b)$, is dependent on the encoded background state, and thus its structure changes as the background state changes. Hence this covariance model has inherent flow dependence. The works \cite{melinc2026unified} and \cite{fan2026physically} identified the same property.

To illustrate this, we performed two single observation BLUE experiments, with a latitude-shifted $1^\circ$ lat-lon model grid, using temperature observations at 500 hPa near London ($51.5^\circ$ N, $0^\circ$ E) with a departure of, $d=1\;\text{K}$ and an observation error of $\sigma_o=0.8\;\text{K}$, for the dates 2021-04-27T00:00:00Z and 2021-04-29T00:00:00Z. The analysis increment from the BLUE estimation in the single observation case at a grid point reduces to
\begin{align}
    \delta\mathbf{x} = \mathbf{B}\cdot({\sigma_b}^2 + {\sigma_o}^2)^{-1}\cdot \mathbf{d}
\end{align}

\begin{figure}[htbp]
  \centering
  \includegraphics[width=\textwidth]{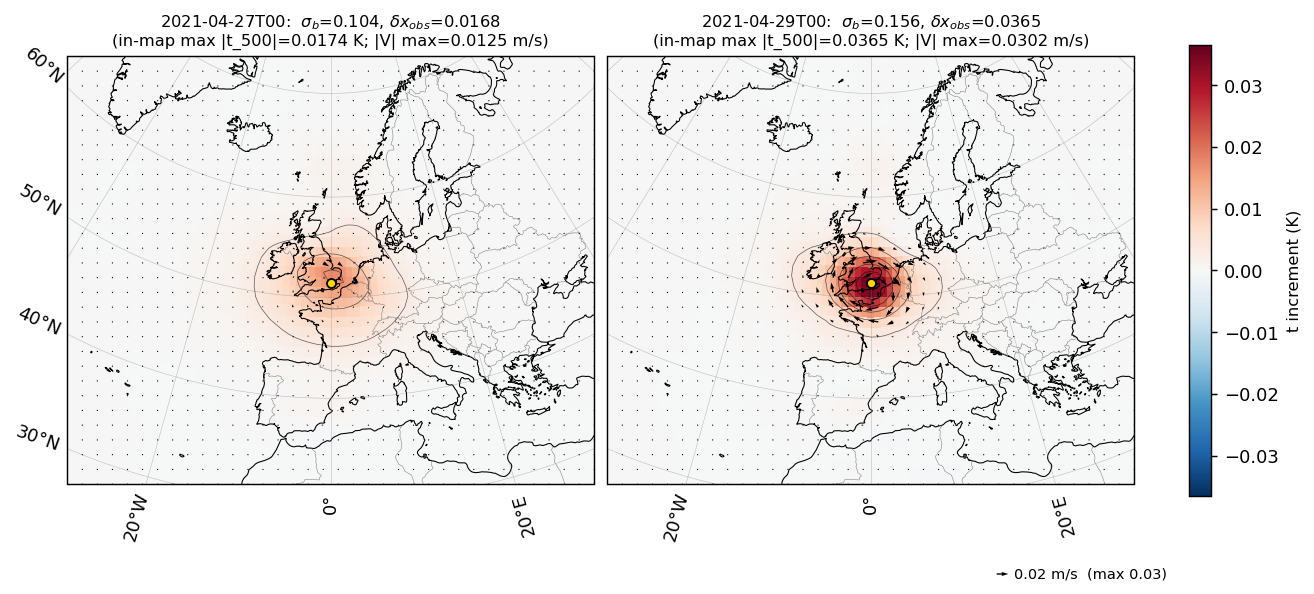}
  \caption{Analysis increment for temperature and wind at 500 hPa, on 2021-04-27T00:00:00Z and 2021-04-29T00:00:00Z from a single observation BLUE experiment. The observation for each day was temperature at 500 hPa near London ($51.5^\circ$ N, $0^\circ$ E) (marked with a yellow dot) with a departure of $d=1\;\text{K}$ and an observation error standard deviation of $\sigma_o=0.8\;\text{K}$.}
  \label{fig:flow-dependency-time}
\end{figure}

Looking at Figure~\ref{fig:flow-dependency-time}, which contains the resulting analysis increments of temperature and wind at 500 hPa, it is clearly visible that the structure of the background error covariance is different between the dates and the only reason for this is that B is parameterised by the background state.

\begin{figure}[htbp]
  \centering
  \includegraphics[width=0.95\textwidth]{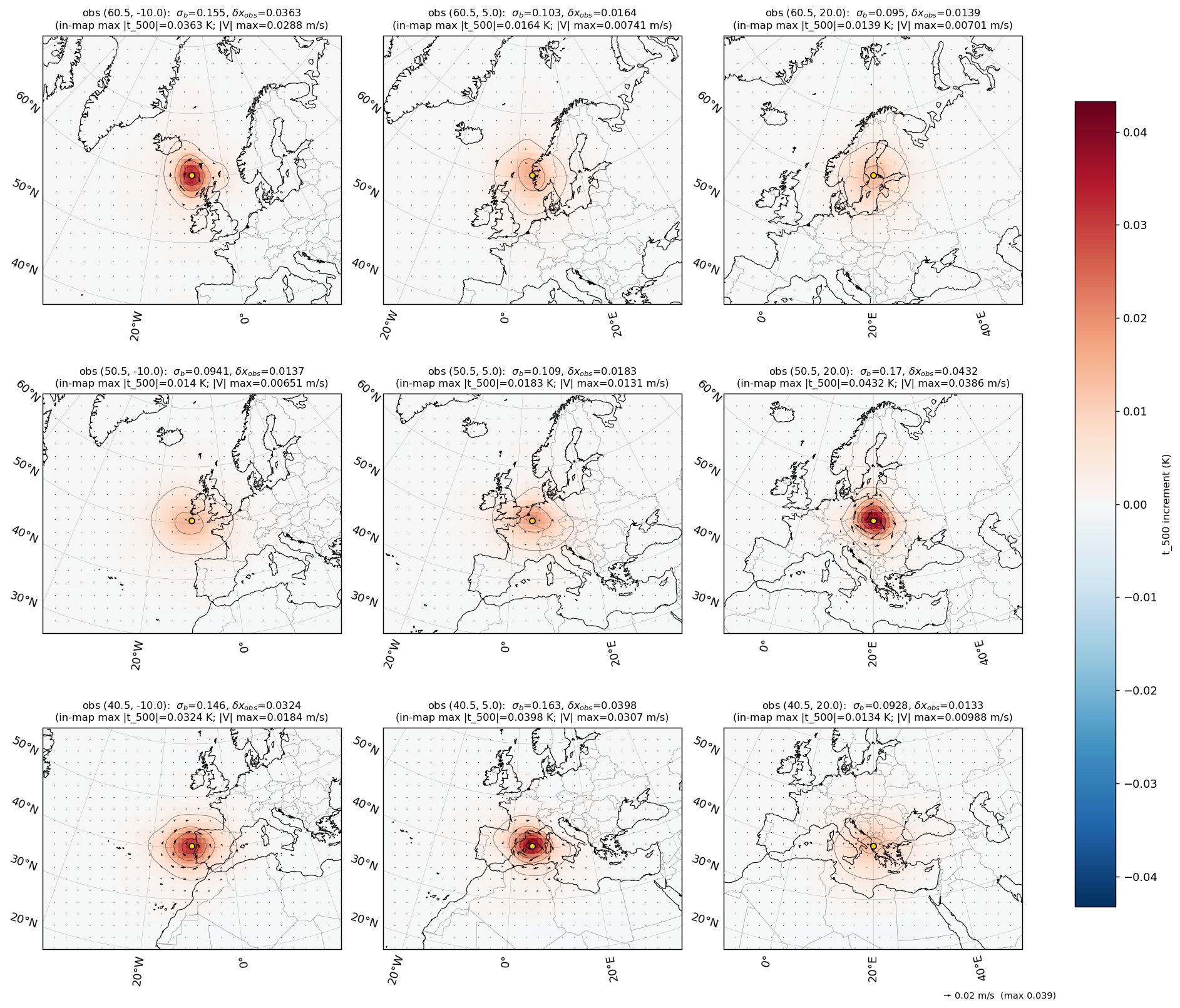}
  \caption{Analysis increments of temperature and wind at 500 hPa for single 500 hPa temperature observations ($d=1\;\text{K}$, $\sigma_o=0.8\;\text{K}$) at nine locations (yellow dots), each assimilated separately with the 2021-04-27T00:00:00Z background. Panel titles give $\sigma_b$ and the increment at the observation, $\delta x_{obs}$, and each panel is centered on the observation location}
  \label{fig:flow-dependency-spatial}
\end{figure}

To examine how the background error varies on a single date, we repeated the experiment for the 2021-04-27T00:00:00Z background with the same observation ($d=1\;\text{K}$, $\sigma_o=0.8\;\text{K}$) placed separately at nine locations on a $3\times3$ grid over Europe ($40.5$--$60.5^\circ$N, $10^\circ$W--$20^\circ$E). Figure~\ref{fig:flow-dependency-spatial} shows the resulting temperature and wind increments at 500 hPa. The background error spread at the observation, $\sigma_b = (H B H^{\mathrm{T}})^{1/2}$, varies by a factor of approximately two across the grid, from $0.0797$ to $0.167\;\text{K}$, and the increment at the observation scales from $0.0098$ to $0.0415\;\text{K}$. Since $\sigma_b^2 \ll \sigma_o^2$, each observation changes the analysis by only a small amount.

\begin{figure}[htbp]
  \centering
  \includegraphics[width=0.95\textwidth]{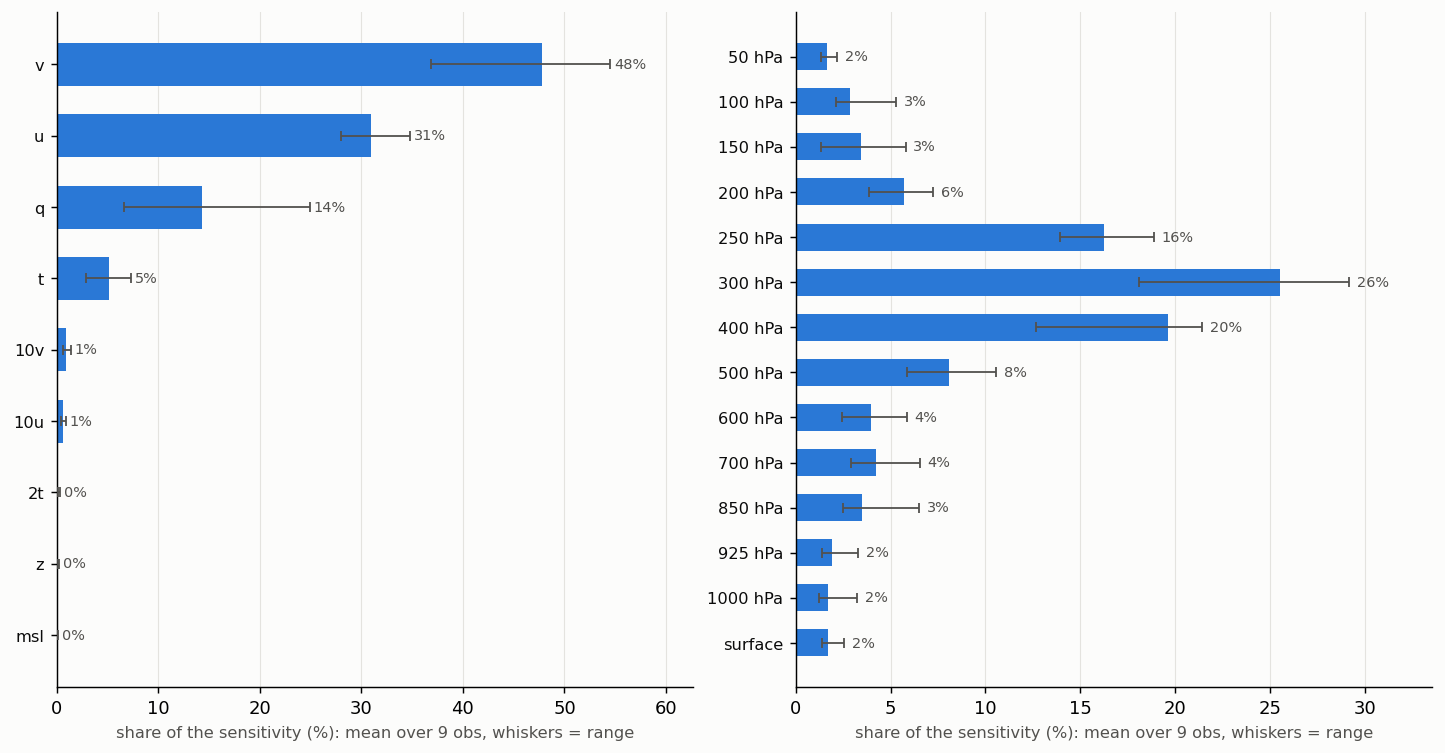}
  \caption{Share of the sensitivity by variable and pressure level (mean over the nine observations in Figure~\ref{fig:flow-dependency-spatial}). The whiskers show the range.}
  \label{fig:flow-dependency-sensitivity-share}
\end{figure}

\begin{figure}[htbp]
  \centering
  \includegraphics[width=0.95\textwidth]{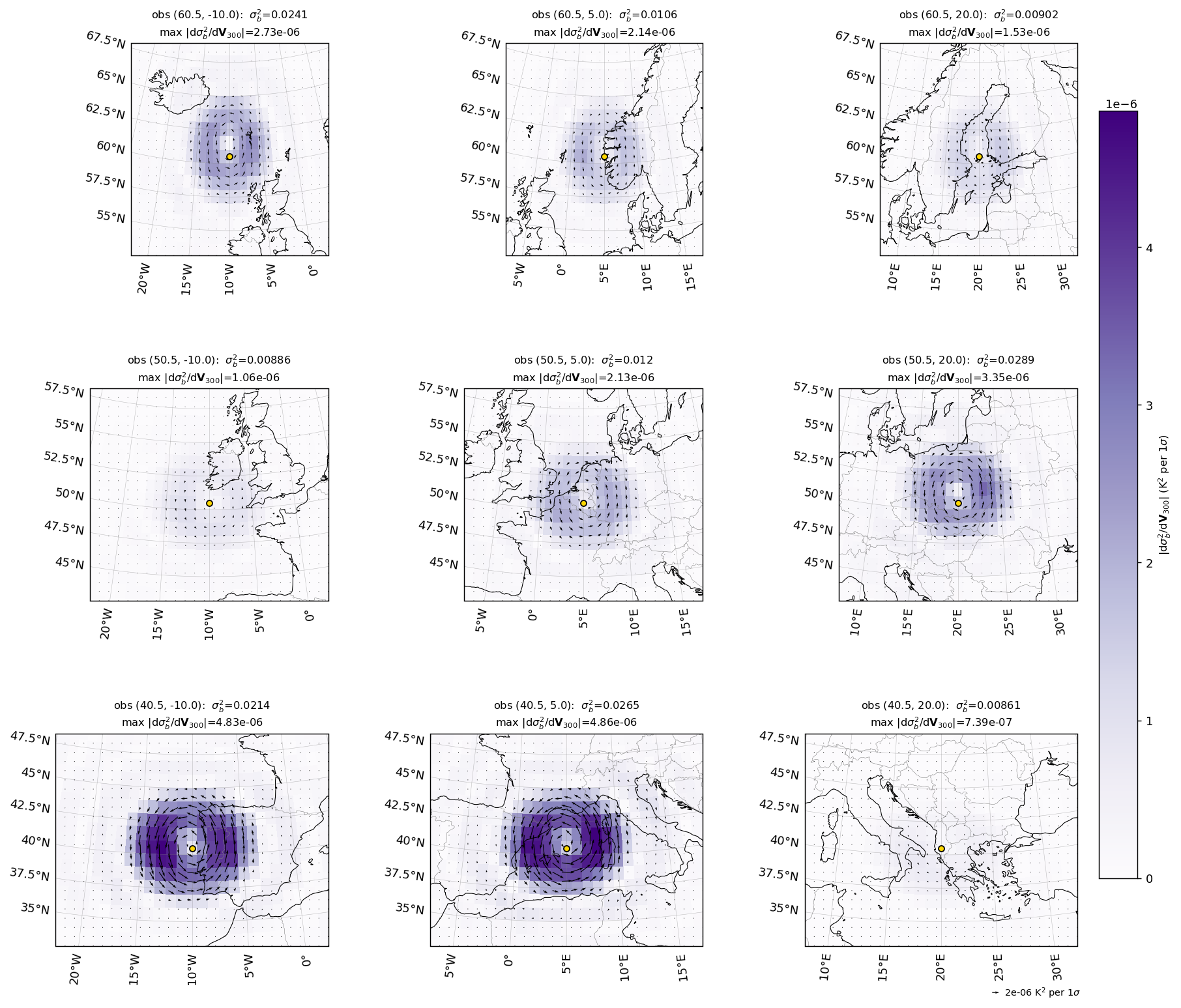}
  \caption{Sensitivity of $\sigma_b^2$ to the background state's 300 hPa wind. The arrows represent the combined zonal and meridional sensitivities. The shading represents the magnitude of the combined sensitivity. The yellow dots correspond to the same observation locations as in Figure~\ref{fig:flow-dependency-spatial}.}
  \label{fig:flow-dependency-sensitivity-wind}
\end{figure}

\begin{figure}[htbp]
  \centering
  \includegraphics[width=0.95\textwidth]{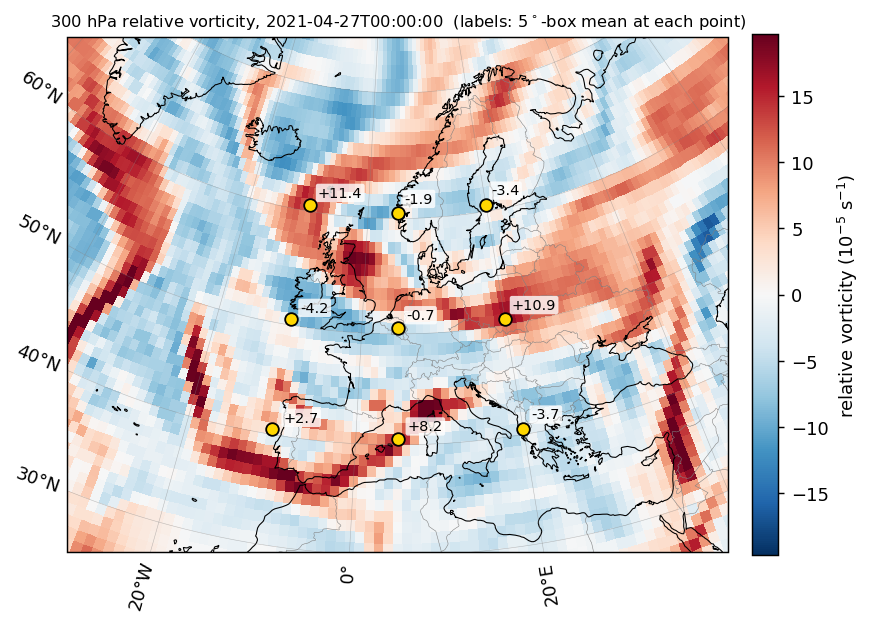}
  \caption{Relative vorticity of the 2021-04-27T00:00:00Z background state at 300 hPa. The yellow dots correspond to the same observation locations as in Figure~\ref{fig:flow-dependency-spatial}.}
  \label{fig:flow-dependency-backgroud-vorticity}
\end{figure}

To identify which features of the background are responsible, we computed the gradient of $\sigma_b^2 = \mathbf{H}\cdot \mathbf{G}(\mathbf{x}_b)\cdot \mathbf{B}_\mathbf{z} \cdot \mathbf{G}(\mathbf{x}_b)^{\mathrm{T}}\cdot \mathbf{H}^{\mathrm{T}}$ with respect to the background state $\mathbf{x}_b$, scaled by one standard deviation of each variable. The sensitivity lies mainly in the 500 hPa to 200 hPa pressure levels, peaking at 300 hPa, and is dominated by wind and specific humidity, as can be seen in Figure~\ref{fig:flow-dependency-sensitivity-share}. At every observation location, the sensitivity to the 300 hPa wind has the same cyclonic circulation structure, as can be seen in Figure~\ref{fig:flow-dependency-sensitivity-wind}. If we look at the relative vorticity of the background state at 300 hPa, see Figure~\ref{fig:flow-dependency-backgroud-vorticity}, we see that the observation locations with the largest spread lie beneath the cyclonic flow at 300 hPa in the background state while all five observation locations beneath anticyclonic flow have smaller values. This suggests that for this background state the B matrix has learned some degree of flow dependence on circulation in the 500 hPa to 200 hPa pressure levels.

\subsection{Reconstruction Errors}

\begin{figure}[htbp]
  \centering
  \includegraphics[width=0.9\textwidth]{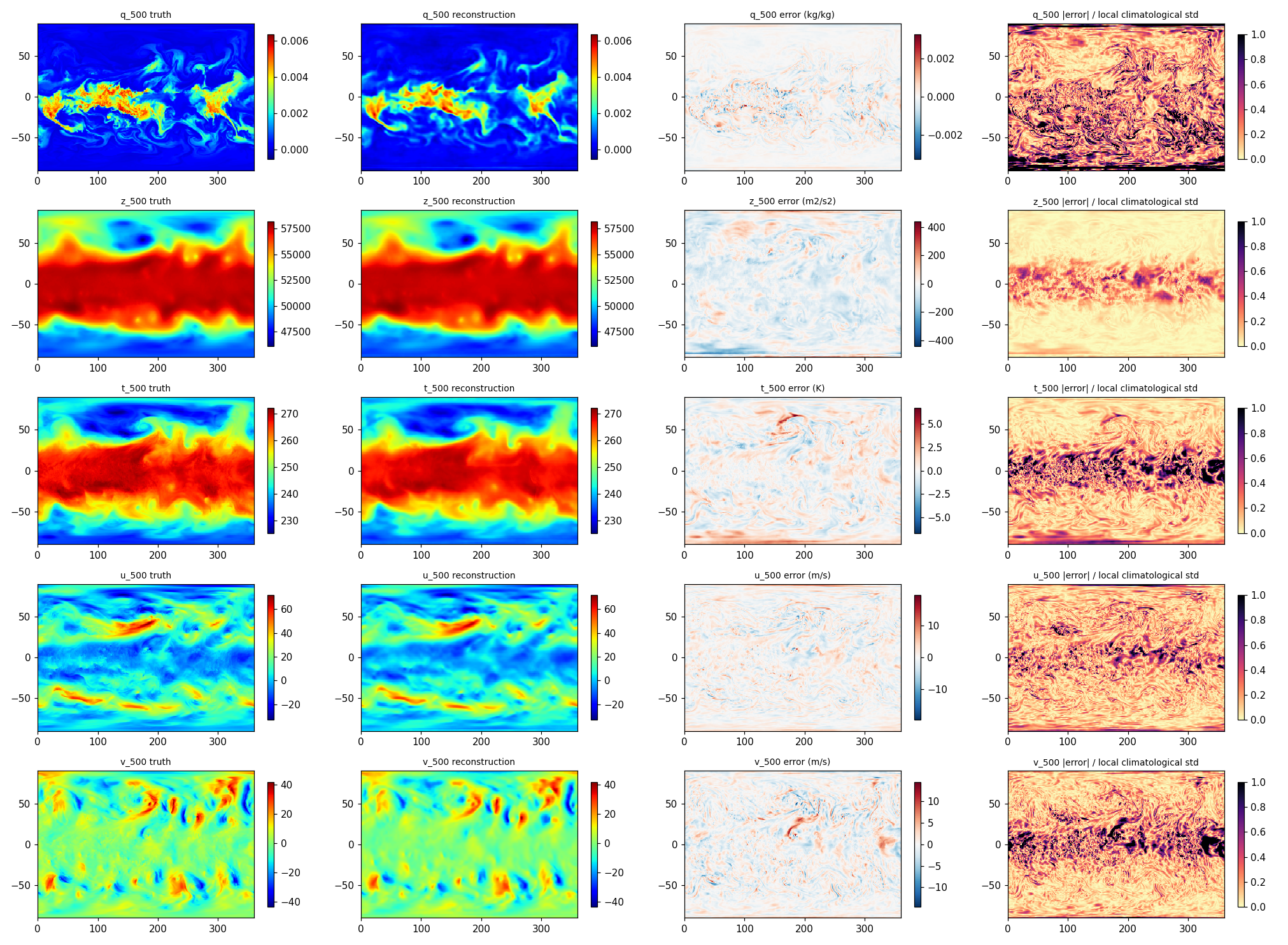}
  \caption{Reconstruction errors for selected variables at 2021-01-01T06:00:00. \textbf{Column 1} shows the original data. \textbf{Column 2} show the reconstruction after passing the original data through the autoencoder. \textbf{Column 3} shows the absolute error. \textbf{Column 4} shows the error relative to the climatological spread at each point with the color scale saturating at 1. On each row, the original and reconstruction plots share the same scale, but otherwise scales are not shared.}
  \label{fig:recon-accuracy}
\end{figure}

The autoencoder described in Section~\ref{sec:method} reproduces the large-scale state well, as can be seen for example in Figure~\ref{fig:recon-accuracy}. However, we found that for this autoencoder the reconstruction errors were much larger than typical differences between ensemble members that our latent space B was estimated from. This can be seen in Table~\ref{tab:recon-accuracy}, column RMSE/$\sigma_{\mathrm{ens}}$ where RMSE divided by the standard deviation of the background ensemble has been averaged over 2021. In data assimilation, one of the main sources of background error information comes from the differences between forecasts of ensembles of analysis. For any autoencoder based background error covariance model to be truly effective, it must be able to distinguish between these states which differ by about the background uncertainty $\sigma_{\mathrm{ens}}$, and not just distinguish arbitrary states which differ by about the climatological uncertainty $\sigma_{\mathrm{clim}}$. Otherwise much of this information is lost to the model.

\begin{table}[htbp]
\caption{Averaged reconstruction error statistics for selected variables for 2021. $\sigma_{\mathrm{clim}}$ is the climatological standard deviation computed over the 19 years of training data, and $\sigma_{\mathrm{ens}}$ is the standard deviation of the model space background forecasts used to estimate the latent space B matrix.}
\label{tab:recon-accuracy}
\centering
\small
\begin{tabular}{lrrr}
\hline
Variable & RMSE & RMSE/$\sigma_{\mathrm{clim}}$ & RMSE/$\sigma_{\mathrm{ens}}$ \\
\hline
  q\_500   & 0.0003942 &                   0.434 &                  4.057 \\
  q\_850   &  0.001045 &                   0.523 &                  5.643 \\
  t\_500   &    0.8263 &                   0.341 &                  4.782 \\
  t\_850   &     1.359 &                   0.420 &                  4.837 \\
  u\_500   &      2.05 &                   0.261 &                  3.411 \\
  u\_850   &     1.771 &                   0.363 &                  4.172 \\
  v\_500   &      1.99 &                   0.342 &                  3.283 \\
  v\_850   &     1.662 &                   0.398 &                  3.890 \\
  z\_500   &      48.3 &                   0.113 &                  4.168 \\
  z\_850   &     41.08 &                   0.114 &                  3.365 \\
\hline
\end{tabular}
\end{table}

While quantifying the reconstruction errors of the autoencoder on states provides useful insights, it does not give a full picture for how well the autoencoder distinguish ensemble members and thus preserve increments, in particular, how well the linearised decoder can reconstruct increments.

As a baseline, we first quantified how well differences between ensemble members were preserved when members were passed through the autoencoder. Let $\delta \mathbf{x}_i^{(k)}=\mathbf{x}_i^{(k)}-\mathbf{x}_0^{(k)}$ be the ensemble increment associated with the $i$th perturbed member of the $k$th ensemble, and let $\delta \mathbf{x}_{i, NL}^{(k)}=D(E(\mathbf{x}_i^{(k)})) - D(E(\mathbf{x}_0^{(k)}))$ be its nonlinear reconstruction.

Comparing columns RMS($\delta \mathbf{x}$) and RMSE($\delta \mathbf{x}$, $\delta \mathbf{}x_{NL}$) of Table~\ref{tab:recon-accuracy-inc}, we see that the average RMSE between the original increment and its nonlinear reconstruction are close in size to the RMS of original increments, meaning that the autoencoder preserves only a small fraction of the ensemble perturbations, and therefore it is limited in its ability to distinguish between ensemble members.

However, the latent space $\mathbf{B}$ does not use the nonlinear round trip to map latent perturbations to physical space. Instead, the decoder is linearised about the background state, such that a latent increment $\delta \mathbf{z}$ is mapped to $\mathbf{G}(\mathbf{x}_b)\cdot\delta\mathbf{z}$. As mentioned above, $\mathbf{G}(\mathbf{x}_b)$ is the Jacobian of the decoder about the encoded background $\mathbf{z}_b=E(\mathbf{x}_b)$. We therefore also quantified how well ensemble increments are preserved when the increment is formed in latent space and mapped back with the linearised decoder. Taking the control member as the linearisation point, the linear reconstruction was defined as, $\delta \mathbf{x}_{i, TL}^{(k)}=\mathbf{G}\left(\mathbf{x}_0^{(k)}\right)\cdot(E(\mathbf{x}_i^{(k)}) - E(\mathbf{x}_0^{(k)}))$.

Replacing the decoder with its linearisation had little impact on the RMSE, as can be seen by the similarity between columns RMSE($\delta \mathbf{x}$, $\delta \mathbf{x}_{NL}$) and RMSE($\delta \mathbf{x}$, $\delta \mathbf{x}_{TL}$) of Table~\ref{tab:recon-accuracy-inc}, indicating that linearising the decoder adds little error beyond what the decoder already introduces, meaning that the decoder is close to linear and that the tangent-linear approximation of the decoder used in $\mathbf{B}$ is valid over the scale of the ensemble perturbations.

\begin{table}[htbp]
\caption{Averaged increment reconstruction error statistics for selected variables for 2021. Columns 2, 3, and 5 contain the average RMS of increments $\delta \mathbf{x}_{i}^{(k)}$, $\delta \mathbf{x}_{i, NL}^{(k)}$, and $\delta \mathbf{x}_{i, TL}^{(k)}$ over the period. Column 4 contain the average RMSE of $\delta \mathbf{x}_{i}^{(k)}$ vs. $\delta \mathbf{x}_{i, NL}^{(k)}$ over the period. And, column 6 contain the average RMSE of $\delta \mathbf{x}_{i}^{(k)}$ vs. $\delta \mathbf{x}_{i, TL}^{(k)}$ over the period.}
\label{tab:recon-accuracy-inc}
\centering
\small
\begin{tabular}{lrrrrr}
\hline
Variable & RMS($\delta \mathbf{x}$) & RMS($\delta \mathbf{x}_{NL}$) & RMSE($\delta \mathbf{x}$, $\delta \mathbf{x}_{NL}$) & RMS($\delta \mathbf{x}_{TL}$) & RMSE($\delta \mathbf{x}$, $\delta \mathbf{x}_{TL}$) \\
\hline
 q\_500   & 0.0001772 &  7.969e-05 &       0.0001593 &  7.968e-05 &       0.0001593 \\
 q\_850   & 0.0004381 &  0.0002052 &       0.0003842 &  0.0002051 &       0.0003842 \\
 t\_500   &    0.2299 &    0.08419 &          0.2215 &    0.08414 &          0.2215 \\
 t\_850   &    0.4048 &     0.1822 &          0.3627 &     0.1821 &          0.3627 \\
 u\_500   &    0.7993 &     0.3595 &           0.707 &     0.3593 &          0.7071 \\
 u\_850   &    0.6647 &     0.3359 &          0.5595 &     0.3356 &          0.5597 \\
 v\_500   &     0.785 &      0.354 &          0.6913 &     0.3538 &          0.6914 \\
 v\_850   &    0.6555 &     0.3477 &          0.5365 &     0.3474 &          0.5367 \\
 z\_500   &     13.45 &      9.492 &           11.23 &      9.476 &           11.22 \\
 z\_850   &     14.07 &      10.21 &            9.99 &       10.2 &           9.987 \\
\hline
\end{tabular}
\end{table}

\FloatBarrier

\section{Conclusion}
\label{sec:conclusion}

Ultimately, this work shows promise for a machine-learning-based approach to background error covariance modelling, confirming what previous studies have reported \cite{melinc2026unified, fan2026physically}. The single observation experiments demonstrate that the B matrix model presented here can capture plausible, flow dependent background error covariance structures that satisfy physical relationships such as geostrophic balance. The key advantage of an autoencoder-based approach is, therefore, that control variable transforms can be learned from data rather than built from hand-crafted components such as balance operators. This approach potentially leaves room for new relationships to be discovered from data, compared to what is traditionally captured in a B matrix model. Additionally, because of the autoencoder-based approach's dependence on the background state $\mathbf{z}_b$, it captures flow dependent background error covariance structures.

Despite these encouraging results, we do not believe the full potential of the approach has been realised here, and our findings show that obtaining a high-quality background error covariance in practice is not straightforward. The main issue that we identify is that the autoencoder must be able to distinguish background forecasts and thus represent background error increments, not only atmospheric states. For our model, the scale of the reconstruction error of ensemble increments was comparable to the increments themselves, meaning that a key source of flow dependent background error information was largely lost when mapped through the latent space. Furthermore, the scales of these errors were similar when the linearised decoder was used, suggesting that this is a limitation of the learned representation itself.

\section*{Open Research Statement}

The the autoencoder and covariance model, the trained autoencoder weights, the estimated diagonal latent-space covariance, and the JEDI model interface used for the single-observation 3D-Var experiment are archived on Zenodo~\cite{adams2026aebcode}. The autoencoder was trained on ERA5 reanalysis data~\cite{hersbach2020era5}, obtained from the Copernicus Climate Change Service Climate Data Store~\cite{era5pl_entry, era5pl_dataset, era5sl_entry, era5sl_dataset} and interpolated to a latitude-shifted (cell centered) 1$^\circ$ lat-lon grid. Ensembles of 6-hour forecasts, made with ECMWF's AIFS (v1.0) forecast model~\cite{lang2024aifs} initialised from the ERA5 ensemble members~\cite{era5pl_entry, era5pl_dataset, era5sl_entry, era5sl_dataset}, were used to estimate the latent covariance. The trained AIFS weights are available on Hugging Face~\cite{aifs2025hf}. The single-observation 3D-Var experiment used the JEDI components OOPS~\cite{jcsda_oops}, VADER~\cite{jcsda_vader}, IODA~\cite{jcsda_ioda} and UFO~\cite{jcsda_ufo}, at the commits given in the references.

\section*{Conflict of Interest Disclosure}

The authors declare there are no conflicts of interest for this manuscript.

\section*{Acknowledgements}

The computational work for this article was fully performed on resources of the National Supercomputing Centre, Singapore (https://www.nscc.sg).

\bibliographystyle{plain}
\bibliography{references}

\end{document}